\documentclass[%
 reprint,
superscriptaddress,
 amsmath,amssymb,
aps,
]{revtex4-2}

\usepackage{graphicx}
\usepackage{dcolumn}
\usepackage{hyperref}
\usepackage{csquotes}

\usepackage[
margin=0.5in,
]{geometry}

\begin{document}

\preprint{APS/123-QED}

\title{Phase-Stable OAM-Spectrum Detector}

\author{Nilakshi Senapati}
\email{nilakshisenapati0408@gmail.com}
\author{Radhika Prasad}
\author{Anand K Jha}
\email{akjha@iitk.ac.in}
\affiliation{%
	Department of Physics, Indian Institute of Technology Kanpur, Kanpur, UP 208016, India
}

\date{\today}

\begin{abstract}

The existing methods for measuring the orbital angular momentum(OAM) spectrum require strict interferometric stability, which makes them unsuitable for field deployment. In this work, we present a Sagnac-interferometer-based OAM Schmidt-mode detector that enables accurate and intrinsically stable measurement of the OAM Schmidt spectrum of entangled photons. In contrast to existing interferometric implementations, the common-path architecture provides exceptional phase stability, making the technique robust and long-term stable without realignment, which is suitable for the practical quantum photonic applications.

\end{abstract}


\maketitle

\section{Introduction}
High-dimensional quantum information protocols offer several advantages, including enhanced security in quantum communication \cite{cerf2002prl, nikolopoulos2006pra}, improved measurement sensitivity in quantum metrology \cite{ambrosio2013natcommun, senapati2026apl, jha2011pra}, and stronger tests of the foundations of quantum mechanics \cite{kaszlikowski2000prl, dada2011natphy}. Following the demonstration that the orbital angular momentum (OAM) of a photon provides a high-dimensional basis \cite{barnett1990pra, allen1992pra, law2004prl, yao2006oe}, OAM-entangled states of signal and idler photons generated through parametric down-conversion (PDC) have emerged as a natural platform for high-dimensional quantum information applications. Although complete characterization of a general OAM-entangled state requires full quantum state tomography, the experimentally relevant class of OAM-entangled states generated using a Gaussian pump beam can be completely characterized through measurements of the OAM Schmidt spectrum \cite{law2004prl, torres2003pra}. This spectrum is defined by the probability $S_l$ of detecting the signal and idler photons with OAM values $l\hbar$ and $-l\hbar$, respectively.

On the experimental front, several techniques have been developed for measuring the angular Schmidt spectrum. The earlier approaches relied on fiber-based projective measurements \cite{mair2001nature, jha2010prl, peeters2007pra}. While conceptually straightforward, these techniques are highly inefficient since the number of required measurements scales with the dimensionality of the input spectrum \cite{qassim2014josab} and it suffers from significant optical losses \cite{jha2011pra}. 
Fiber efficiency falls drastically with mode orders, rendering them incapable of capturing the true high-dimensional OAM spectrum \cite{ma2023science}. To overcome these limitations, a second class of techniques was developed based on measuring the angular coherence function and subsequently inferring the Schmidt spectrum \cite{kulkarni2017natcommun, jha2011pra, pires2010prl}. Although these methods enable measurement of the true high-dimensional OAM spectrum, they require stringent interferometric phase stability condition. Consequently, translating high-dimensional quantum state measurements from controlled laboratory demonstrations to practical real-world deployment remains a significant experimental challenge.

Henceforth, despite these advances, a measurement technique that simultaneously combines high accuracy, intrinsic phase stability, robustness against environmental perturbations, and field deployability has remained elusive. Such a capability is indispensable for practical implementations of high-dimensional quantum information systems outside carefully controlled laboratory environments. Here, we address this challenge by introducing a Sagnac-interferometer-based OAM Schmidt-mode detector that enables accurate, robust, intrinsically stable, and realignment-free measurement of the true angular Schmidt spectrum. The common-path geometry of the Sagnac interferometer eliminates the stringent stability requirements associated with conventional interferometric implementations, thereby providing a pathway towards field-deployable platform for reliable characterization of high-dimensional OAM-entangled states.

\section{Theory}
In the context of spontaneous parametric down conversion (SPDC) process, a pump photon at higher frequency down-converts into two entangled photons of lower frequencies, referred to as the signal and idler \cite{schneeloch2016jopt, walborn2010phyrep}. The state generated by type-I SPDC in the transverse-momentum basis is given by:
\begin{equation}
	|\psi_{si}\rangle =\iint V(\boldsymbol{q_{s}, \boldsymbol{q_{i}}}) \Phi(\boldsymbol{q_{s}, \boldsymbol{q_{i}}}) |\boldsymbol{q_{s}}\rangle |\boldsymbol{q_{i}}\rangle d^{2}\boldsymbol{q_{s}} d^{2}\boldsymbol{q_{i}},  \label{two-photon1}
\end{equation}
where $p,s,i$ denote the pump, signal and idler respectively. $V(\boldsymbol{q_{s}, \boldsymbol{q_{i}}}) $ is the pump field amplitude and $\Phi(\boldsymbol{q_{s}, \boldsymbol{q_{i}}})$ is the phase-matching function. The state vectors of the signal and idler photons in the transverse momentum basis are $ |\boldsymbol{q_{s}}\rangle $ and $|\boldsymbol{q_{i}}\rangle$.
For studying the spatial entanglement properties of SPDC photons, the two-photon state $|\psi\rangle_{si}$ is represented in the Laguerre-Gaussian (LG) basis as:
\begin{equation}
	|\psi\rangle_{si} = \sum_{l_{s}} \sum_{p_{s}} \sum_{l_{i}} \sum_{p_{i}} C_{l_{s},p_{s}}^{l_{i},p_{i}} |l_{s},p_{s}\rangle_{s} |l_{i},p_{i}\rangle_{i}. \label{tpstate}
\end{equation}
where, $l_p, l_{s},l_{i}$ are the OAM mode indices of the pump, signal, and idler, respectively and $|l_{s},p_{s}\rangle_{s}$ represents the state of the signal photon with indices etc. The $C_{l_{s},p_{s}}^{l_{i},p_{i}}$ can be written as \cite{miatto2011pra, yao2011njp}:
\begin{equation}
	C_{l_{s},p_{s}}^{l_{i},p_{i}} = \iint V(\boldsymbol{q_s},\boldsymbol{q_i}) \Phi(\boldsymbol{q_{s}, \boldsymbol{q_{i}}}) LG_{l_s}^{p_s *}(\boldsymbol{q_{s}}) LG_{l_i}^{p_i}(\boldsymbol{q_{i}}) d^{2}\boldsymbol{q_{s}} d^{2}\boldsymbol{q_{i}}. 
\end{equation}
Here, $\boldsymbol{q_s}=(q_{sx},q_{sy})$ and $\boldsymbol{q_i} = (q_{ix}, q_{iy})$ denote the transverse momentum coordinates of the signal and idler photons, respectively. Now after doing the coordinate transformation to cylindrical coordinate $\boldsymbol{q_{s}}=(\rho_{s}\cos\phi_{s}, \rho_{s}\sin\phi_{s})$, $\boldsymbol{q_{i}}=(\rho_{i}\cos\phi_{i}, \rho_{i}\sin\phi_{i})$ we can write the $C_{l_{s},p_{s}}^{l_{i},p_{i}}$ as,
\begin{align}
	C_{l_{s},p_{s}}^{l_{i},p_{i}} = \iint_{0}^{\infty}  \iint_{-\pi}^{\pi} V(\rho_{s},\rho_{i},\phi_{s},\phi_{i}) \Phi(\rho_{s},\rho_{i},\phi_{s},\phi_{i}) \notag\\  LG_{l_s}^{p_s *}(\rho_{s},\phi_{s})  LG_{l_i}^{p_i}(\rho_{i},\phi_{i}) \rho_{s} \rho_{i} d\rho_{s} d\rho_{i} d\phi_{s} d\phi_{i}. 
\end{align}
The probability of detecting the signal and idler photons with OAM $l_s \hbar$ and $l_i \hbar$ is $P_{l_s}^{l_i}$, which is given by
\begin{equation}
	P_{l_s}^{l_i} = \sum_{p_s=0}^{\infty} \sum_{p_i=0}^{\infty} |C_{l_{s},p_{s}}^{l_{i},p_{i}}|^{2}.
\end{equation}
When $l_p=0$, conservation of OAM leads to $l_s=-l_i$ and, in this case Eq.~\ref{tpstate} takes the following Schmidt-decomposed form:
\begin{equation}
	|\psi\rangle_{si} = \sum_l \sqrt{S_{l}} |l_s\rangle |-l_i\rangle.
\end{equation}
Here $S_l = P_{l}^{-l}$ is called the OAM Schmidt spectrum which can be finally written as \cite{kulkarni2018pra}:
\begin{align}
	S_{l} = \frac{1}{4\pi^{2}} \iint_{-\infty}^{\infty} \rho_{s} \rho_{i} \biggl| \iint_{-\pi}^{\pi} V(\rho_{s},\rho_{i},\phi_{s},\phi_{i}) \notag\\ \Phi(\rho_{s},\rho_{i},\phi_{s},\phi_{i}) e^{-il(\phi_{s}-\phi_{i})} d\phi_{s} d\phi_{i} \biggr|^{2} d\rho_{s} d\rho_{i}.\label{slth}
\end{align}
From Eq.~\ref{slth} we can numerically calculate the OAM-Schmidt spectrum by putting the pump field amplitude $V(q_{s},q_{i},\phi_{s},\phi_{i}) $ and the phase-matching function $\Phi(q_{s},q_{i},\phi_{s},\phi_{i})$. Here we use Gaussian pump and the phase-matching function is given by-
\begin{equation}
	\Phi(\rho_{s},\rho_{i},\phi_{s},\phi_{i}) = \rm{sinc}\biggl( \frac{\Delta k_{z} L}{2} \biggr) \exp\biggl(i\frac{\Delta k_{z} L}{2} \biggr), \label{phasematching}
\end{equation}
where $L$ is the thickness of the crystal, $\Delta k_{z}$ is the phase mismatching parameter. We obtain the signal photon state in terms of the density matrix elements, $W_s(\rho_1, \phi_1,\rho_2, \phi_2)$, by taking the partial trace over the idler photon \cite{prasad2026prapp}.  As shown in Ref.~\cite{schneeloch2016jopt}, the phase-matching function can be well approximated by a Gaussian function. Using this Sinc to Gaussian approximation, the cross-spectral density function becomes:
	\begin{align}
		W_{s}(\rho_{1}, \phi_{2}, \rho_{2}, \phi_{2}) = \exp{\biggl[ -\biggl(\frac{1}{\sigma_{I}^2} + \frac{1}{\sigma_{\mu}^2} \biggr) \frac{(\rho_1^2 + \rho_2^2)}{2}\biggr]} \notag \\  \exp{\biggl[ \biggl( \frac{1}{\sigma_{\mu}^2} - \frac{1}{\sigma_{I}^2}  \biggr)  \rho_1 \rho_2 \cos(\phi_1 - \phi_2)\biggr]} \label{fullW}
	\end{align}
	where $\frac{1}{\sigma_{I}^2} = \frac{1}{(\omega_{p}^2 + \sigma_{-}^{2})}$ and $\frac{1}{\sigma_{\mu}^{2}} = \frac{1}{8\omega_{p}^2} + \frac{1}{8\sigma_{-}^{2}}$. Here $\omega_{p}$ is the beam waist of the pump and $\sigma_{-}=\sqrt{\frac{L\lambda_{p}}{4\pi}}$, $L$ denotes the crystal length, $\lambda_{p}$ is the wavelength of the pump. As the crystal length increases, the reconstruction error also increases; nevertheless, Ref.~\cite{prasad2026prapp} demonstrates that the Gaussian approximation remains reasonably accurate even for a crystal length of 5 mm. After performing radial averaging over $W_{s}(\rho_{1}, \phi_{2}, \rho_{2}, \phi_{2})$, we get the signal photon angular cross-spectral density:
	\begin{align}
		W_s(\phi_{1},\phi_{2}) = \int_{0}^{\infty} W_{s} (\rho_1, \phi_1, \rho_2 = \rho_1, \phi_2) \rho_1 d\rho_1. 
	\end{align}
	From Eq.~\ref{fullW}, we see that $W_s(\phi_1,\phi_2)$ depends only on the angular difference, $\Delta\phi = \phi_1-\phi_2$, hence it can be written as $W_s(\Delta \phi)$.

\section{Experiment}
\subsection{Measurement Scheme}
It was shown in Ref.\cite{jha2011pra}, the angular coherence function $W_{s}(\phi_{1},\phi_{2})$ between two angular position $\phi_1$ and $\phi_2$ corresponding to the individual signal or idler photon has the following form:
\begin{equation}
	W_{s}(\phi_{1},\phi_{2}) \rightarrow W_{s}(\Delta\phi) = \frac{1}{2\pi} \sum_{l=-\infty}^{\infty} S_{l} e^{-il\Delta\phi},
\end{equation}
where $\Delta\phi=\phi_2-\phi_1$. Therefore, using the Fourier transform relation the OAM-Schmidt spectrum becomes \cite{kulkarni2017natcommun},
\begin{equation}
	S_{l} = \int_{-\pi}^{\pi} W_{s}(\Delta\phi) e^{il\Delta\phi}d\Delta\phi. \label{sl}
\end{equation}
Once we obtain $W_{s}(\Delta\phi)$, then we can get the OAM-Schmidt spectrum using the Eq.~\ref{sl}. The Schmidt spectrum of two-photon entangled states can be inferred through one-particle measurement and this has already been demonstrated for orbital angular momentum \cite{kulkarni2017natcommun, kulkarni2018pra, jha2011pra}, spatial \cite{pires2010prl}, radial \cite{prasad2026jopt} and polarization \cite{walborn2006nature} degrees of freedom. In this  experiment we measure cross-cpectral density function $W_{s}(\boldsymbol{\rho_1}, \boldsymbol{\rho_2})$ in transverse coordinate $(\boldsymbol{\rho}=(x,y))$ and numerically construct $W_s(\Delta \phi)$. Finally we implement Eq.~\ref{sl} to get the OAM Schmidt spectrum. 
\begin{figure*}
	\centering
	\includegraphics[width=\textwidth]{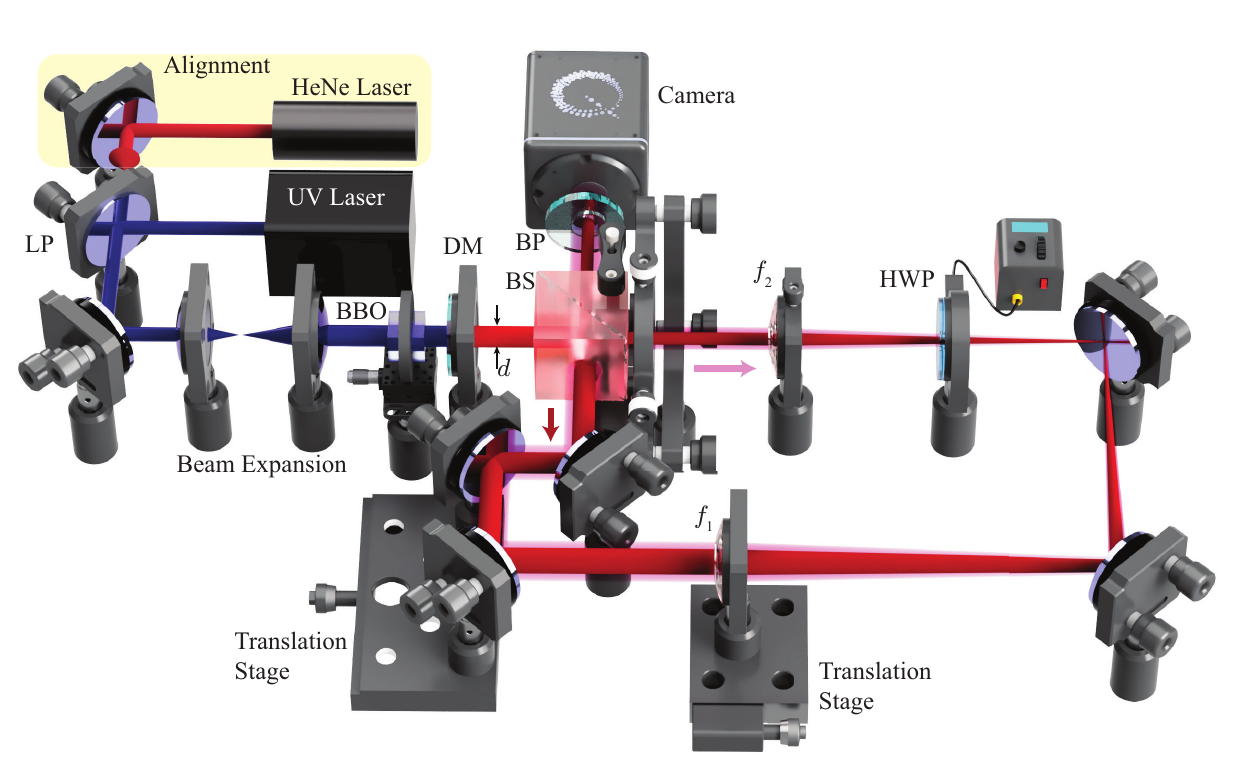}
	\caption{Sagnac-interferometer based experimental setup to measure OAM spectrum. LP: Longpass filter to transmit HeNe and reflect UV; BBO: $\beta$-Barium Borate crystal; DM: Dichroic mirror to transmit SPDC photons and block UV; BS: Beam Splitter; HWP: Half-Wave Plate; BP: Bandpass filter of bandwidth 10 nm centered at 710 nm. We have used Hamamatsu's ORCA Quest-2 camera for the experiment. He–Ne laser is used only for aligning the interferometer and is switched off when the UV laser is in use. The two interfering alternatives are represented by different shades of red: dark red for the beam reflected at the beam splitter (BS) and light red for the beam transmitted through the BS.}
	\label{fig:setup}
\end{figure*}

We use common-path Sagnac-based interferometry as presented in Fig.~\ref{fig:setup}, which provides exceptional phase stability due to its common-path architecture. We use the meassurement technique presented in \cite{prasad2026prapp} to get the $W_s(\boldsymbol{\rho_1},\boldsymbol{\rho_2})$ experimentally. The interferometer measures any cross-spectral density function $W_{s}\left(\boldsymbol{\rho}_1, \boldsymbol{\rho_2}\right)$ that is Schell-model type \cite{prasad2025oe, prasad2026jopt}, or in other words, any $W_{s}\left(\boldsymbol{\rho_1}, \boldsymbol{\rho_2}\right)$ that can be expressed as $W_s(\boldsymbol{\rho_1},\boldsymbol{\rho_2}) = \sqrt{I_s(\boldsymbol{\rho}_1)I_s(\boldsymbol{\rho}_2)}\mu_s(\boldsymbol{\rho}_1-\boldsymbol{\rho}_2)$. We note that the single-photon detection probability at the low-flux level and intensity at the high-flux level convey the same information, as far as calculating averaged quantities are concerned \cite{mandelwolf1995}. $I_s(\boldsymbol{\rho}_1)=W_s(\boldsymbol{\rho}_1,\boldsymbol{\rho}_1)$ is the transverse position probability of the signal photon and $\mu_s(\boldsymbol{\rho_1}-\boldsymbol{\rho_2})$ represents the degree of spatial coherence function which depend only on the difference coordinate $(\boldsymbol{\rho}_1-\boldsymbol{\rho}_2)$. It can be numerically shown that for type-I, collinear, degenerate SPDC process, $W_{s}\left(\boldsymbol{\rho_1}, \boldsymbol{\rho_2}\right)$ is a Schell-model type function \cite{bhattacharjee2023josaa, prasad2026jopt}.
\begin{figure*}
	\centering
	\includegraphics[width=\textwidth]{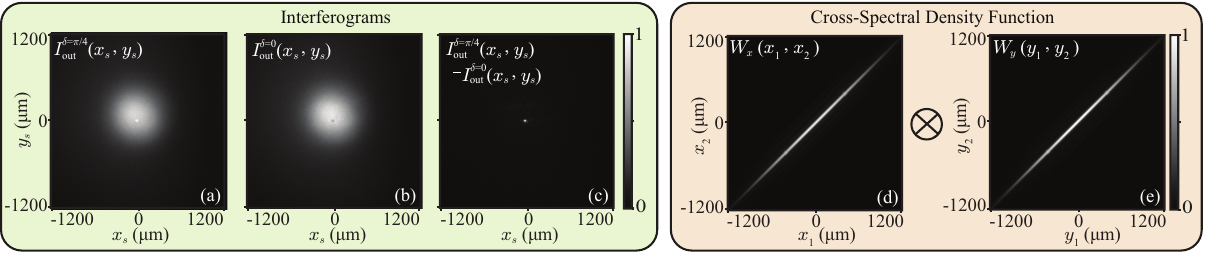}
	\caption{Experimental measurements and reconstructions for $L=1\rm{mm}$ and $w_{p}=1014\mu\rm{m}$: (a), (b) are recorded interferograms at $\delta = \pi/4$ and $\delta=0$ respectively; (c) is subtraction of the interferograms; (d) and (e) are reconstructed cross-spectral density functions.}
	\label{fig:interferograms}
\end{figure*}
The interferometer shown in Fig.~\ref{fig:setup} consists of a $4f$ lens configuration for controlling the magnification and a half-wave plate (HWP) for phase control. The field is magnified by a factor of $m=f_1/f_2$ in alternative 1 (light red), where the beam is transmitted twice through the beam splitter, and demagnified by the same factor $m$ in alternative 2 (dark red), where the beam is reflected twice at the beam splitter.
The detection probability $I_{s}^\delta\left(\boldsymbol\rho\right)$ at the camera plane is given by (for details see Ref.~\cite{prasad2025oe}): 
\begin{equation}
	I_{\text{out}}^\delta\left(\boldsymbol{\rho}\right)= I_s\left(m \boldsymbol{\rho} \right) + I_s\left(\frac{\boldsymbol{\rho}}{m} \right)-2W_s\left(m\boldsymbol{\rho}, \frac{\boldsymbol{{\rho}}}{m} \right) \cos (4 \delta),
\end{equation}
\begin{figure*}
	\centering
	\includegraphics[width=.9\textwidth]{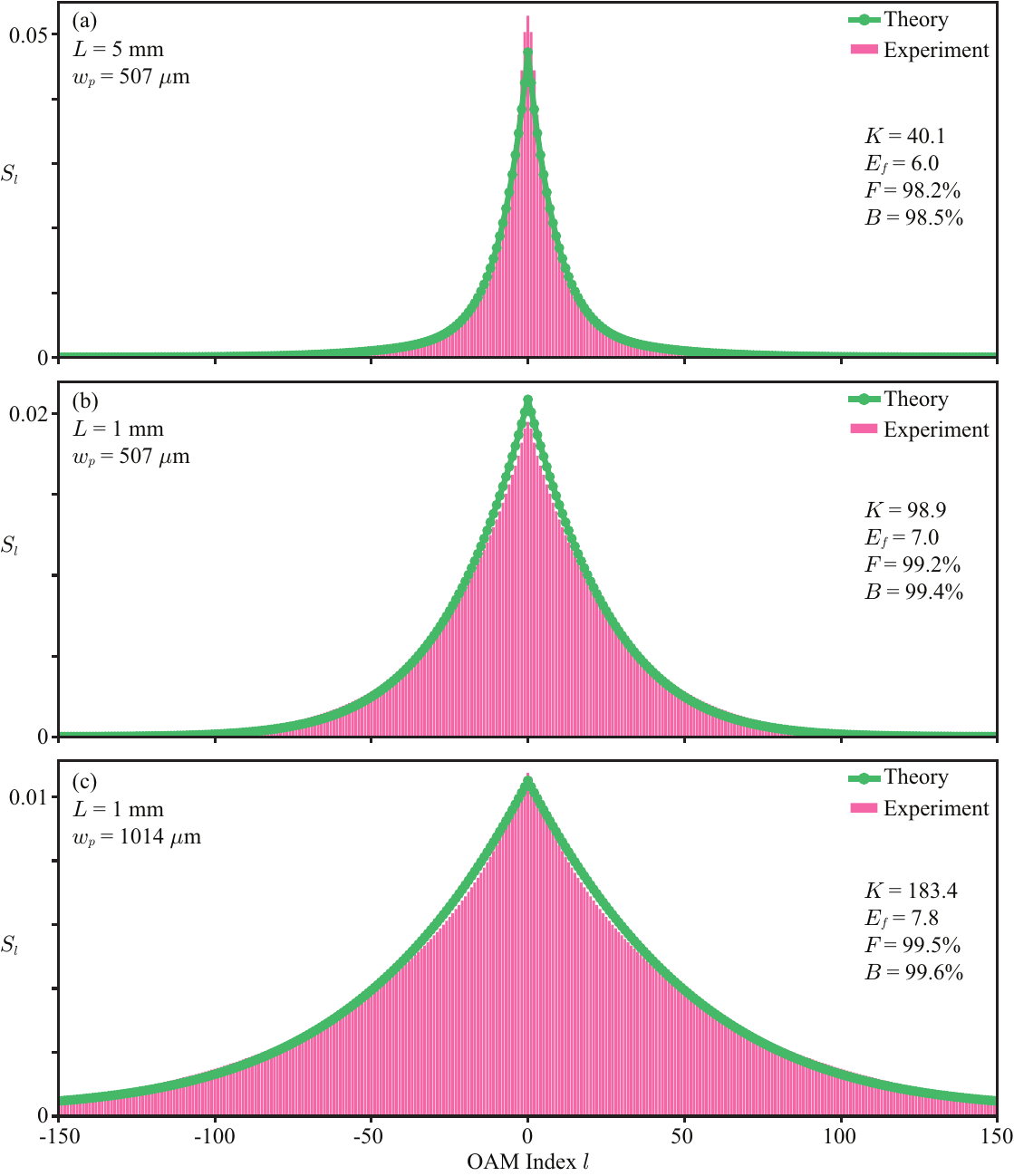}
	\caption{Experimental Results: OAM-Schmidt spectrum of two-photon entangled state is measured using Sagnac-based common path interferometry setup for different crystal thickness and pump beam-waist.}
	\label{fig:Expt}
\end{figure*}
\begin{figure*}
	\centering
	\includegraphics[width=.6\textwidth]{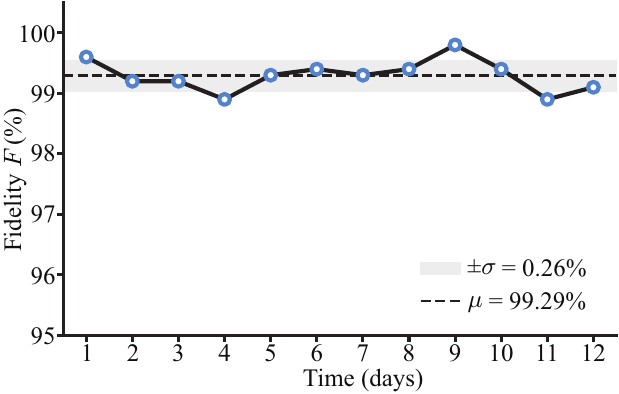}
	\caption{Long-term stability without realignment: Fidelity of the measured angular Schmidt spectrum recorded over 12 consecutive days without realignment of the optical setup.}
	\label{fig:stability}
\end{figure*}
where $\boldsymbol{\rho}=(x,y)$ is the transverse position at the camera plane and $\delta$ is HWP angle with respect to the horizontal axis. We take the beam splitter to be 50:50 and the cross-spectral density function $W_s\left(m\boldsymbol{\rho}, \frac{\boldsymbol{\rho}}{m} \right)$ to be real. $I_s\left(m \boldsymbol\rho\right)$ and  $ I_s\left(\frac{\boldsymbol\rho}{m}\right)$  are the detection probabilities of the individual interfering alternatives. Now $W_s\left(m\boldsymbol{\rho}, \frac{\boldsymbol{\rho}}{m} \right)$ can be measured by recording the interferograms $I_{\text{out}}^{\delta}(\boldsymbol\rho)$ at $\delta=0$ and $\delta=\pi/4$, since
\begin{align}
	W_s\left(m\boldsymbol{{\rho}}, \frac{\boldsymbol{{\rho}}}{m} \right) =\frac{\left[I_{\text{out}}^{\delta=\pi / 4}(\boldsymbol{\rho})-I_{\text{out}}^{\delta=0}(\boldsymbol{\rho})\right]}{4}.
\end{align}
To obtain the coherence function, one needs to measure $I_{s}(m\rho)$ and $I\bigl(\frac{\rho}{m}\bigr)$. For the latter measurement, the beam splitter is removed so that only one interfering alternative reaches the camera, allowing $I\bigl(\frac{\rho}{m}\bigr)$ to be measured directly. Since it is a common-path interferometer, $I(m\rho)$ cannot be measured directly; however, it can be obtained by rescaling the measured $I\bigl(\frac{\rho}{m}\bigr)$. The degree of coherence function can therefore be obtained as \cite{prasad2026prapp},
\begin{equation}
	\mu_s\left(m\boldsymbol{\rho}, \frac{\boldsymbol{\rho}}{m} \right) = \frac{W_s\left(m\boldsymbol{\rho}, \frac{\boldsymbol{\rho}}{m} \right)}{\sqrt{I_s(m \boldsymbol{\rho})I_s(\frac{\boldsymbol{\rho}}{m})}}=\frac{\bigl[I_{\text{out}}^{\delta=\frac{\pi}{4}}(\boldsymbol\rho)-I_{\text{out}}^{\delta=0}(\boldsymbol\rho)\bigr]}{4\sqrt{I_s(m \boldsymbol{\rho})I_s(\frac{\boldsymbol{\rho}}{m})}}.
\end{equation}
One important point to note that, although the measured quantities are all
intensities and hence involve single-point functions, the degree of coherence function $\mu_s\left(m\boldsymbol{\rho}, \frac{\boldsymbol{\rho}}{m} \right)$ is a two-point correlation function. As we considered for Schell-model type field, we write: $\mu_s\left(m\boldsymbol{\rho}, \frac{\boldsymbol{\rho}}{m} \right) =\mu_s\left(m\boldsymbol{\rho} -\frac{\boldsymbol{\rho}}{m} \right)=\mu_s\left[\boldsymbol\rho\left(m-\frac{1}{m}\right)\right]$, which makes it dependent on only one variable. Thus, from the experimental measurements, one can obtain $\mu_s\left(m\boldsymbol{\rho}-\frac{\boldsymbol{\rho}}{m} \right)$ for a given value of $m$. We note that we use the method described in \cite{prasad2026prapp} to reconstruct the two-point correlation function $\mu_s(\boldsymbol\rho_1, \boldsymbol\rho_2)$ where $\boldsymbol{\rho_1}=m\boldsymbol{\rho}$, $\boldsymbol{\rho_{2}}=\frac{\boldsymbol{\rho}}{m}$. Once $\mu_s(\boldsymbol\rho_1, \boldsymbol\rho_2)$ is reconstructed, one can numerically obtain the cross-spectral density function $W_s(\boldsymbol\rho_1, \boldsymbol\rho_2)$ using $W_s(\boldsymbol{\rho_1},\boldsymbol{\rho_2})=\sqrt{I_s(\boldsymbol{\rho_1})I_s(\boldsymbol{\rho_2})}\mu_s(\boldsymbol{\rho_1}-\boldsymbol{\rho_2})$. 
After measuring $W_s(\boldsymbol{\rho}_1,\boldsymbol{\rho}_2)$, we first transform from Cartesian to polar coordinates using $\boldsymbol{\rho}_1=(x_1,y_1)=(\rho_1\cos\phi_1,\rho_1\sin\phi_1)$ and $\boldsymbol{\rho}_2=(x_2,y_2)=(\rho_2\cos\phi_2,\rho_2\sin\phi_2)$, yielding $W_s(\rho_1,\phi_1,\rho_2,\phi_2)$. We then average this function over the radial degrees of freedom to obtain $W_s(\phi_1,\phi_2)$, which depends only on the angular difference $\Delta\phi=\phi_1-\phi_2$. Finally, we apply the Fourier transform given in Eq.~\ref{sl} to retrieve the OAM Schmidt spectrum. The obtained OAM spectrum is normalized such that $\sum_l S_{l}=1$ and $\int_{-\pi}^{\pi} W(\phi_1, \phi_1) d\phi_1=1$.

Figure~\ref{fig:setup} illustrates the experimental setup. A continuous-wave UV laser ($\lambda=355$ nm, beam waist $507~\mu$m) pumps a $1$-mm-long type-I BBO crystal to generate collinear SPDC photon pairs, while a dichroic mirror removes the residual pump light. A $4f$ imaging system, consisting of lenses with focal lengths $f_1=400$ mm and $f_2=200$ mm, images the crystal plane onto an ORCA-Quest-2 qCMOS camera ($4096\times2304$ pixels, with a pixel size of $4.6~\mu$m). This configuration provides magnification factors of $m=2$ and $1/m=1/2$ in the two interferometer alternatives. The lens separation is adjusted to $600$ mm using a translation stage. Since the co-propagating signal and idler fields have identical spatial distributions, their combined interferogram is equivalent to that produced by either field individually. A half-wave plate (HWP) controls the relative phase $\delta$, and the interferograms are recorded with an exposure time of $0.5$s. The experimentally measured interferograms corresponding to constructive interference ($\delta =\pi/4$) and destructive interference ($\delta =0$) are shown in Figs.~\ref{fig:interferograms}(a) and (b) respectively. Their difference, shown in (c), is used to reconstruct the cross-spectral density functions $W_s(x_1, x_2)$ and $W_s(y_1, y_2)$, presented in (d) and (e), respectively.  Importantly, since the measurement depends only on the relative phase between the two interfering alternatives, phase contributions from other optical components, such as mirrors, do not affect the reconstruction. This common-path configuration therefore provides intrinsic phase stability without requiring precise phase calibration of individual optical components.

\subsection{Results}

By implementing this measurement scheme we have obtained upto 183 dimensional OAM Schmidt spectrum of entangled two-photon state with 99.5\% fidelity. The experimental results are presented in Fig.~\ref{fig:Expt}. Here we show the OAM Schmidt spectrum for three different settings of crystal length ($L$) and pump beam waist ($\omega_p$): (a) $L=5\rm{mm}, \omega_p=507\mu\rm{m}$, (b) $L=1\rm{mm}, \omega_p=507\mu\rm{m}$, and (c) $L=1\rm{mm}, \omega_p=1014\mu\rm{m}$. We calculate the Schmidt number $K$, which quantifies the dimensionality of generated sates and is calculated using the formula $K=1/\sum_l S_l^2$. For the three diﬀerent settings the corresponding Schmidt numbers are 40.1, 98.9 and 183.4 respectively. To certify entanglement in this work, we calculate the entanglement of formation $E_f=-\sum_{l} S_{l} \log_{2}S_{l}$ \cite{bennett1996pra,walborn2006nature, prevedel2011natphy, schneeloch2019natcom}, where $E_{f}>0$ confirms that the state is entangled.  The generation accuracy is calculated using a fidelity ($F$) parameter which is defined as \cite{prasad2026prapp},
\begin{equation}
	F = \biggl[1 - \frac{\sum_{l} (S_{l}^{\rm{th}} - S_{l}^{\rm{expt}})^{2}}{\sum_{l} (S_{l}^{\rm{th}} - \langle S_{l}^{\rm{th}}\rangle)^{2}}\biggr] \times 100\%
\end{equation}
where $S^{\rm{th}}_l$ and $S^{\rm{expt}}_l$ are the discrete probability distributions corresponding to the theory and experiment respectively and $\langle S_{l}^{\rm{th}}\rangle$ is the mean of $S_{l}^{\rm{th}}$. The $S_{l}^{\rm{th}}$ is calculated numerically using the Eq.~\ref{slth}. For the three cases, fidelity values are $98.2$\%, $99.2$\% and $99.5$\% respectively. 
Along with $F$, the measured spectra were compared using the fidelity metric Bhattacharyya coefficient $\biggl(B = \sqrt{S_l^{\rm{th}} S_l^{\rm{expt}}} \biggr)$ \cite{bhattacharyya1943bcms}, which measures how much two probability distributions overlap. For the three different settings the corresponding $B$(in \%) values are 98.5\%, 99.4\%, 99.6\% respectively. This emphasize on the fact that, this measurement scheme enables highly accurate retrieval of the OAM Schmidt spectrum according to both widely used quantifiers $F$ and $B$. We note that effects due to background noise or intensity interpolations do not introduce appreciable error in the reconstructed OAM spectrum. This is because most such noise sources are phase-insensitive and thus get canceled in the two-shot subtraction procedure. The near-perfect match ensures that the measured Schmidt-spectrum is the true theoretical angular Schmidt spectrum of PDC photons.

To evaluate the long-term phase stability and robustness of the proposed OAM Schmidt-mode detector, we performed repeated measurements of the angular Schmidt spectrum over a period of 12 consecutive days without any realignment of the optical setup. The OAM spectrum was recorded at 24-hour intervals, and the measured spectra were compared using the fidelity metric ($F$). The detector exhibited a mean fidelity of 99.29\%, with a remarkably small standard deviation ($\sigma$) of only 0.26\%, demonstrating excellent measurement reproducibility, long-term phase stability and negligible degradation in performance over the entire measurement period. While it takes only 3 secs to measure the OAM Schmidt-spectrum by taking one complete set experimental data. The exceptional temporal stability and reproducibility enabled by the common-path Sagnac geometry demonstrate the phase-stability and the robustness of the detector for reliable characterization of high-dimensional OAM-entangled states. We note that this measurement technique for retrieving the OAM spectrum is applicable for single-photon states, two-photon entangled states, and both high- and low-light-level conditions.

\section{Conclusion}
In conclusion, we have proposed and experimentally demonstrated a Sagnac-interferometer-based OAM Schmidt-mode detector for accurate measurement of the angular Schmidt spectrum and presented measurement of 183-dimensional OAM-entangled states generated via SPDC. Unlike existing approaches, which either rely on a large number of fiber-based projective measurements or demand stringent interferometric phase stability, the proposed common-path architecture provides intrinsically stable, robust, and background-subtracted measurements without requiring any realignment over extended periods of operation. The detector achieves measurement fidelities exceeding 99\% with a standard deviation below 0.3\%, demonstrating exceptional long-term reproducibility and phase stability. These attributes establish the proposed technique as a robust platform for reliable characterization of high-dimensional photonic entanglement and pave the way for practical quantum communication, quantum sensing, and other emerging quantum photonic technologies.

\vspace{1em}

\paragraph*{\textbf{Data Availability:}}  Data underlying the results presented in this paper are not publicly available at this time but may be obtained from the authors upon reasonable request.

\vspace{1em}

\paragraph*{\textbf{Conflict of interest:}} The authors have no conflict to disclose.

\vspace{1em}

\paragraph*{\textbf{Funding:}} We acknowledge financial support from the Science and Engineering Research Board through grants STR/2021/000035 and CRG/2022/003070, and from the Department of Science \& Technology,
Government of India through the QuEST grant DST/ICPS/QuST/Theme-I/2019 and the National Quantum Mission (NQM)grant DST/FFT/NQM/QSM/2024/3 for quantum imaging.


\bibliography{cas-refs-rev}

\end{document}